\documentclass[aps,prl,reprint,nofootinbib]{revtex4-2}
\usepackage{asymptote} 
\usepackage{amsmath,amssymb,amsfonts}
\usepackage[colorlinks]{hyperref}
\usepackage{graphicx}
\newcommand{\bw}{\begin{widetext}}
\newcommand{\ew}{\end{widetext}}
\newcommand{\be}{\begin{equation}}
\newcommand{\en}{\end{equation}}
\newcommand{\bee}{\begin{equation}}
\newcommand{\ene}{\end{equation}}
\newcommand{\bea}{\begin{eqnarray}}
\newcommand{\ena}{\end{eqnarray}}
\newcommand{\bes}{\begin{subequations}}
\newcommand{\ens}{\end{subequations}}
\newcommand{\bef}{\begin{figure}}
\newcommand{\enf}{\end{figure}}

\def\to{\rightarrow}

\def\d{{\rm d}}

\begin{document}
%\linenumbers

%%%%%%%%%%%%%%%%%%%%%%%%%%%%%%%%%%%%%%%%%%%%%

\title{Direct Detection of Light Dark Matter via Nitrogen-Vacancy Spin Transitions}

\author{Kai Ma}
\email[Electronic address: ]{kai@xauat.edu.cn}
\affiliation{Faculty of Science, Xi'an University of Architecture and Technology, Xi'an, 710055, China}

\date{\today}

\begin{abstract}
We propose a mechanism for the direct detection of light dark matter (DM) 
based on localized spin transitions in negatively charged nitrogen-vacancy (${\rm NV}^{-}$) centers in diamond.
The intrinsic zero-field spin splitting of $11.9\,\mu{\rm eV}$ 
extends the kinematic mass reach of elastic scattering down to a few eV.
For a $100\,{\rm g}$ diamond target with an ${\rm NV}^{-}$ concentration of $10$ ppm and a one-year exposure,
assuming negligible backgrounds and a detection efficiency of $100\%$, 
the projected $90\%$ C.L. sensitivity to the spin-dependent DM--electron cross section reaches
$2.1\times10^{-42}\,{\rm cm^2}$ at $m_\chi\simeq22\,{\rm eV}$.
Inelastic scattering provides access to theoretically motivated $\mu{\rm eV}$-scale dark-sector mass splittings,
while exothermic and absorptive scattering extend the kinematic mass reach well below the eV scale.
Although the low-mass projections are subject to astrophysical constraints, 
the projected sensitivity to absorptive scattering is up to four orders of magnitude stronger 
than the existing CDEX-10 constraint in the mass range $130\,{\rm eV}\lesssim m_\chi\lesssim600\,{\rm eV}$.
\end{abstract}

%\preprint{KEK}

\maketitle

\textit{Introduction}---
A wide range of cosmological and astrophysical observations
provides compelling evidence for the existence of dark matter (DM)
\cite{BertoneHooper2018,Planck:2018vyg}.
Although the evidence is gravitational in origin, 
it is well motivated to explore the possibility of non-gravitational interactions 
between DM and Standard Model (SM) particles.
Probing such interactions is essential for revealing the physical properties of DM.
Despite extensive searches, the mass of DM and its interactions with SM partPandaX:2025rrzicles remain unknown.
Direct detection \cite{Schumann2019}  probes such interactions 
by measuring the energy deposited by Galactic DM in terrestrial targets, 
thereby complementing indirect detection \cite{Gaskins2016} and collider searches \cite{Kahlhoefer2017}.

Searches for nuclear recoils have placed stringent constraints on DM interactions 
at masses of the GeV scale and above \cite{LZ2025,PandaX:2025rrz}.
However, light DM typically produces nuclear recoil energies below the detector threshold.
Scattering off electrons offers an alternative avenue for probing light DM 
while being sensitive to its leptonic interactions \cite{Essig2012,SENSEISNOLAB}.
Nevertheless, eV-scale electronic excitations typically require DM mass at the MeV scale or above 
for elastic scattering \cite{Essig2016Semiconductor}.
The small kinetic energy of light DM thus motivates the use of targets 
with much lower excitation energies \cite{KahnLin2022,Essig2024Review}.

Low-energy excitations in condensed matter,
including quasiparticle excitations in superconductors \cite{Hochberg2016},
phonons in crystals \cite{Knapen:2017ekk},
and magnons in magnetic materials
\cite{TrickleMagnons,Trickle,Esposito:2022bnu,MaroccoWheater2025},
offer promising avenues for extending the mass reach of direct detection.
Such excitations can be exploited to probe both wave-like and particle-like DM.
While the former can be described as a classical oscillating field \cite{Hui2021,CheongRoddWang2025}, 
detection of the latter typically relies on scattering or absorption of DM particles
\cite{KahnLin2022,Berlin:2019uco}.

For elastic scattering of Galactic DM, 
superconducting detectors have placed constraints down to masses of tens of keV \cite{QROCODILE:2024nqm}, 
and existing superconducting-qubit measurements 
have been used to constrain keV-scale DM \cite{HochbergQubit2026}.
Theoretical studies have demonstrated the potential of various condensed matter systems 
to probe keV-scale DM \cite{KahnLin2022}. More recently, 
graphene-based Josephson junctions and transitions between superconducting-qubit eigenstates
have been proposed to probe sub-keV and eV-scale DM
\cite{KimGraphene2025,KimQubitLetter2026,KimQubit2026}.
Nevertheless, the sub-keV mass region remains largely unexplored experimentally.
Exploring different low-energy degrees of freedom in condensed matter is particularly desirable, 
as they can provide complementary sensitivity to different DM interactions.

Transitions between localized electronic spin states offer another possibility for probing light DM.
Of particular interest are negatively charged nitrogen-vacancy (${\rm NV}^{-}$) centers in diamond, 
which possess a localized spin-triplet electronic ground state \cite{Doherty,Gali2008}.
The spin states can be initialized and read out optically \cite{Doherty,Robledo:2011zlo}.
Diamond has previously been proposed as a DM recoil target \cite{Kurinsky}, 
and NV centers as sensors of recoil-induced lattice damage \cite{Rajendran} 
and coherent DM fields \cite{ChigusaElectron,MaQutrit}.
Atomic spin transitions induced by DM scattering 
and pair absorption have also been investigated \cite{Bauer:2025hdq}.
In this Letter, we propose a direct detection mechanism for light DM 
based on localized electronic spin transitions in ${\rm NV}^{-}$ centers in diamond,
which offer intrinsic zero-field splitting, long spin relaxation times, 
and established techniques for spin initialization and readout.

\textit{Spin transitions in ${\rm NV}^{-}$ centers}---
Neglecting hyperfine \cite{Felton:2009kss} and spin-strain \cite{Udvarhelyi2018} 
interactions\footnote{%
These interactions can give rise to additional DM-induced transition channels 
through electron-nuclear spin mixing and spin--phonon coupling, respectively.
We leave their investigation to future work.},
the effective ground-state electronic spin Hamiltonian in the isotropic $g$-factor approximation 
is given by \cite{Doherty}
\begin{equation}
    H_{\rm NV}=D S_z^2+g_e\mu_B{\boldsymbol B}\cdot{\boldsymbol S} \,,
    \label{eq:NVHamiltonian}
\end{equation}
where $g_e\simeq2.003$ is the electron $g$ factor \cite{Felton:2009kss,Doherty}, $\mu_B$ is the Bohr magneton,
${\boldsymbol S}$ is the spin-1 operator, ${\boldsymbol B}$ is the external magnetic field,
and the $z$-axis is defined along the symmetry axis of the ${\rm NV}^{-}$ center.
The parameter $D\simeq11.9\,\mu{\rm eV}$ denotes the zero-field splitting energy \cite{Lourette:2022scy}.
The excitation energies can be tuned by applying
an external magnetic field ${\boldsymbol B}=B\hat{\mathbf z}$.
The energy gaps between the $m_s=0$ and $m_s=\pm1$ states are $\Delta E_\pm=|D\pm g_e\mu_B B|$, 
while that between the $m_s=\pm1$ states is $\Delta E_{\rm DQ}=2g_e\mu_B|B|$.
Both $\Delta E_-$ and $\Delta E_{\rm DQ}$ can be made much smaller than $D$ at different field strengths,
potentially extending the mass reach of direct detection.
Exploiting these low-energy transitions, however, requires careful consideration of residual strain, 
hyperfine interactions, state preparation, and spin-relaxation backgrounds.
Throughout this work, we assume ${\boldsymbol B}=0$.

The selection rules for spin transitions depend on the operators 
through which DM couples to the ${\rm NV}^{-}$ center.
In the $|m_s\rangle$ basis, 
perturbations linear in the transverse spin components $S_x$ and $S_y$ 
can induce single-quantum transitions with $|\Delta m_s|=1$,
whereas those proportional to $S_z$ or the identity operator
cannot induce transitions between different spin states.
Quadratic spin operators can induce both single- and double-quantum transitions \cite{Doherty,Udvarhelyi2018}.
The latter ($|\Delta m_s|=2$) cannot be induced directly by linear spin operators 
and provide access to rank-two spin responses.
Since electric fields and lattice strain can also drive such transitions \cite{Myers2017,MacQuarrie2013},
double-quantum transitions may offer additional avenues for probing spin-independent DM interactions.

In this Letter, we focus on single-quantum transitions induced by operators linear in ${\boldsymbol S}$.
Such transitions are particularly suitable for probing spin-dependent DM interactions.
These localized spin transitions require neither collective spin-wave nor orbital excitations.
Assuming a fixed lattice and a common orbital configuration for the spin triplet, 
the energy transfer to the target is fixed by the spin-level splitting, 
whereas the momentum dependence of the spin-transition form factor is governed
by the spatial distribution of the localized electronic spin density \cite{Gali2008}.

The energy required to induce these spin transitions can be supplied through different DM scattering processes.
While the energy available for elastic scattering is limited by the incident DM kinetic energy, 
exothermic inelastic scattering between nearly degenerate DM states \cite{Graham2010,HeWangZheng2024} 
and DM absorption with an outgoing light fermion
\cite{DrorAbsorption2020,DrorElectron2021,PandaXAbsorption2022}
can also release DM rest-mass energy.
The remarkably low excitation energy of ${\rm NV}^{-}$ centers 
thus provides access to light DM and small mass splittings in the dark sector.
In the following, we investigate these three processes and derive the corresponding projected sensitivities.

\textit{Elastic scattering}---
In the fixed-lattice approximation, energy conservation gives
$\Delta E_\pm={\boldsymbol q}\cdot{\boldsymbol v} -q^2/(2m_\chi)$, 
with momentum transfer ${\boldsymbol q}$ and incident DM velocity ${\boldsymbol v}$.
For a DM particle with speed $v$, the kinematic mass threshold 
for exciting the ${\rm NV}^{-}$ center  is
\begin{equation}
    m_\chi^{\rm min}=\frac{2\Delta E_\pm}{v^2}
    \simeq 23.8\,{\rm eV}
    \left(\frac{\Delta E_\pm}{D}\right)
    \left(\frac{10^{-3}}{v}\right)^2.
    \label{eq:ElasticMassThreshold}
\end{equation}
In the absence of an external magnetic field,
$\Delta E_\pm=D$, and the kinematic mass threshold
can reach approximately $3.55\,{\rm eV}$
for the fastest DM particles in the standard halo model \cite{CDEX2022}.

As a benchmark, we consider a spin-dependent contact interaction 
proportional to ${\boldsymbol S}_\chi\cdot{\boldsymbol S}_e$,
with its strength parameterized by the reference cross section 
$\bar{\sigma}_e^{\rm SD}$ for DM scattering off a free electron.
Assuming that all ${\rm NV}^{-}$ centers are initially prepared in the $m_s=0$ state
and that the orbital configuration remains unchanged during the transition\footnote{
Higher electronic excitations of ${\rm NV}^{-}$ centers require energies of at least approximately 
$0.3\,{\rm eV}$ \cite{Blakley:2023bzw} and become kinematically accessible 
in elastic scattering of the fastest halo DM particles for $m_\chi\gtrsim0.1\,{\rm MeV}$.
Orbital transitions in ${\rm NV}^{0}$ and ${\rm NV}^{-}$ centers, 
which to our knowledge remain unexplored in DM direct detection,
may provide promising avenues for probing complementary DM interactions.},
we obtain, after averaging the squared spin form factor over the direction of the momentum transfer, 
the total spin excitation rate
\begin{equation}
    R_{\rm el}=
    N_{\rm NV}\frac{\rho_\chi}{m_\chi}
    \frac{\bar{\sigma}_e^{\rm SD}}{3\mu_{\chi e}^2}
    \sum_{\pm}\int \d q^2\,
    {\cal F}_{\rm NV}(q)
    \eta\left(v_{\rm min}^{\pm}\right),
    \label{eq:ElasticRate}
\end{equation}
where $N_{\rm NV}$ is the number of active ${\rm NV}^{-}$ centers, 
$\rho_\chi=0.4\,{\rm GeV/cm^3}$ is the local DM mass density \cite{CatenaUllio2010,deSalasWidmark2021},
$\mu_{\chi e}=m_\chi m_e/(m_\chi+m_e)$ is the DM--electron reduced mass,
and $\eta(v_{\rm min})$ is the standard halo integral \cite{Essig2016Semiconductor}, 
with $v_{\rm min}^{\pm}=\Delta E_\pm/q+q/(2m_\chi)$ being the minimum incident DM speed 
required for the corresponding spin transition at momentum transfer $q$.
The angle-averaged squared spin form factor ${\cal F}_{\rm NV}(q)$ is given by
\begin{equation}
    {\cal F}_{\rm NV}(q)=
    \frac{1}{4\pi}\int \d\Omega_{{\boldsymbol q}}
    \left|
        \int d^3r\,e^{i{\boldsymbol q}\cdot{\boldsymbol r}}
        \rho_{\rm NV}({\boldsymbol r})
    \right|^2,
    \label{eq:NVSpinFormFactor}
\end{equation}
where $\rho_{\rm NV}({\boldsymbol r})$ is the normalized electronic spin density of the ${\rm NV}^{-}$ center
with ${\cal F}_{\rm NV}(0)=1$.
In the two-unpaired-electron description of the ${\rm NV}^{-}$ ground state \cite{Gali2008,Doherty},
the normalized spin density is given by
\begin{equation}
    \rho_{\rm NV}({\boldsymbol r})=
    \frac{1}{2}\left[
        |e_x({\boldsymbol r})|^2+|e_y({\boldsymbol r})|^2
    \right],
    \label{eq:NVSpinDensity}
\end{equation}
where $e_x$ and $e_y$ are the two orthonormal defect orbitals occupied by the unpaired electrons.
In a minimal linear-combination-of-atomic-orbitals model \cite{Deng2014}, 
we take $e_x=(2h_1-h_2-h_3)/\sqrt{6(1-s)}$ and $e_y=(h_2-h_3)/\sqrt{2(1-s)}$,
where $h_j$ are the three carbon dangling-bond orbitals 
and $s=\langle h_i|h_j\rangle$ ($i\neq j$) is their common overlap owing to the $C_{3v}$ symmetry.
We model $h_j$ as $sp^3$ hybrids of Slater-type atomic orbitals \cite{Slater1930,HeidariSaani2004},
\begin{equation}
    h_j({\boldsymbol r})=
    \frac{\alpha^{5/2}}{\sqrt{384\pi}}
    (x_j+3{\boldsymbol n}_j\cdot{\boldsymbol x}_j)
    e^{-\alpha x_j/2},
\end{equation}
where ${\boldsymbol r}_j$ denotes the position of the $j$th carbon atom, 
${\boldsymbol x}_j={\boldsymbol r}-{\boldsymbol r}_j$,
$x_j=|{\boldsymbol x}_j|$, and ${\boldsymbol n}_j=-{\boldsymbol r}_j/R_C$.
Taking the vacancy as the origin, 
we adopt ideal tetrahedral geometry with a carbon--vacancy distance
$R_C=1.645\,{\rm \AA}$ \cite{Deng2014}.
Following Slater's shielding rules \cite{Slater1930},
we adopt $\alpha=3.25/a_0\simeq6.142\,{\rm \AA}^{-1}$,
where $a_0$ is the Bohr radius. The resulting orbital overlap is $s\simeq0.1164$.

We consider a $100\,{\rm g}$ diamond target with an ${\rm NV}^{-}$ concentration of $10$ ppm, 
corresponding to approximately $5.0\times10^{19}$ centers.
Concentrations of up to $16$ ppm have been achieved 
in millimeter-scale diamond samples \cite{Acosta2009}.
However, at high defect concentrations, interactions among ${\rm NV}^{-}$ centers 
and with residual paramagnetic nitrogen can enhance longitudinal spin relaxation 
\cite{Acosta2009,Jarmola2012,Mrozek2015,Barry:2019sdg}.

Given the small spin excitation energy, 
cryogenic operation at temperatures well below $D/k_B\simeq138\,{\rm mK}$
is desirable to suppress thermally induced spin transitions.
Ground-state polarization with up to $99\%$ fidelity has been reported 
for an ${\rm NV}^{-}$ ensemble at $25\,{\rm mK}$ \cite{Angerer2017}.
Assuming independent centers, nearly complete ground-state polarization, 
and a one-phonon relaxation mechanism, the total thermal excitation rate is
\cite{Astner2018,Gugler2018}

\cite{Astner2018,Gugler2018}
\begin{equation}
    R_{\rm th}=
    \frac{2N_{\rm NV}}{T_1}
    \frac{1}{e^{D/(k_BT)}-1}
    \simeq
    \frac{2N_{\rm NV}}{T_1}
    e^{-D/(k_BT)},
    \label{eq:ThermalRate}
\end{equation}
where $T_1$ is the longitudinal spin relaxation time in the low-temperature limit, 
and the last approximation holds for $k_BT\ll D$.
Adopting $T_1=8\,{\rm h}$ as an optimistic benchmark \cite{Astner2018}, 
the expected number of thermal excitations per year for our target decreases 
from approximately $10^{11}$ at $T=5\,{\rm mK}$ to $0.1$ at $T=2.5\,{\rm mK}$.
Base temperatures as low as $2.3\,{\rm mK}$ have been achieved with dilution refrigerators \cite{Uhlig2004,Bradley1994}.
For our sensitivity projections, we assume $T\lesssim2.5\,{\rm mK}$, 
such that thermal excitations are negligible 
and essentially all ${\rm NV}^{-}$ centers occupy the $m_s=0$ state in thermal equilibrium.
Maintaining such temperatures in a macroscopic diamond target remains an experimental challenge.

For our idealized sensitivity projection, 
we further assume negligible nonthermal backgrounds
\cite{Jarmola2012,Hall2016,Chen2020,Du2022,AnthonyPetersen2024,Baxter2025}
and a detection efficiency of $100\%$.
Realizing this sensitivity requires the development of readout techniques 
capable of resolving individual spin transitions in macroscopic diamond targets, 
together with effective background suppression \cite{Barry:2019sdg}.
For a one-year exposure, 
the projected $90\%$ C.L. sensitivity to $\bar{\sigma}_e^{\rm SD}$ is obtained by
requiring $2.30$ expected signal events, 
corresponding to the Poisson upper limit for zero observed events in the absence of background.
We adopt the standard halo model with $v_0=220\,{\rm km/s}$, $v_{\rm esc}=544\,{\rm km/s}$,
and $v_E=232\,{\rm km/s}$ \cite{CDEX2022}.

\begin{figure}[t]
    \centering
    \includegraphics[width=\columnwidth]{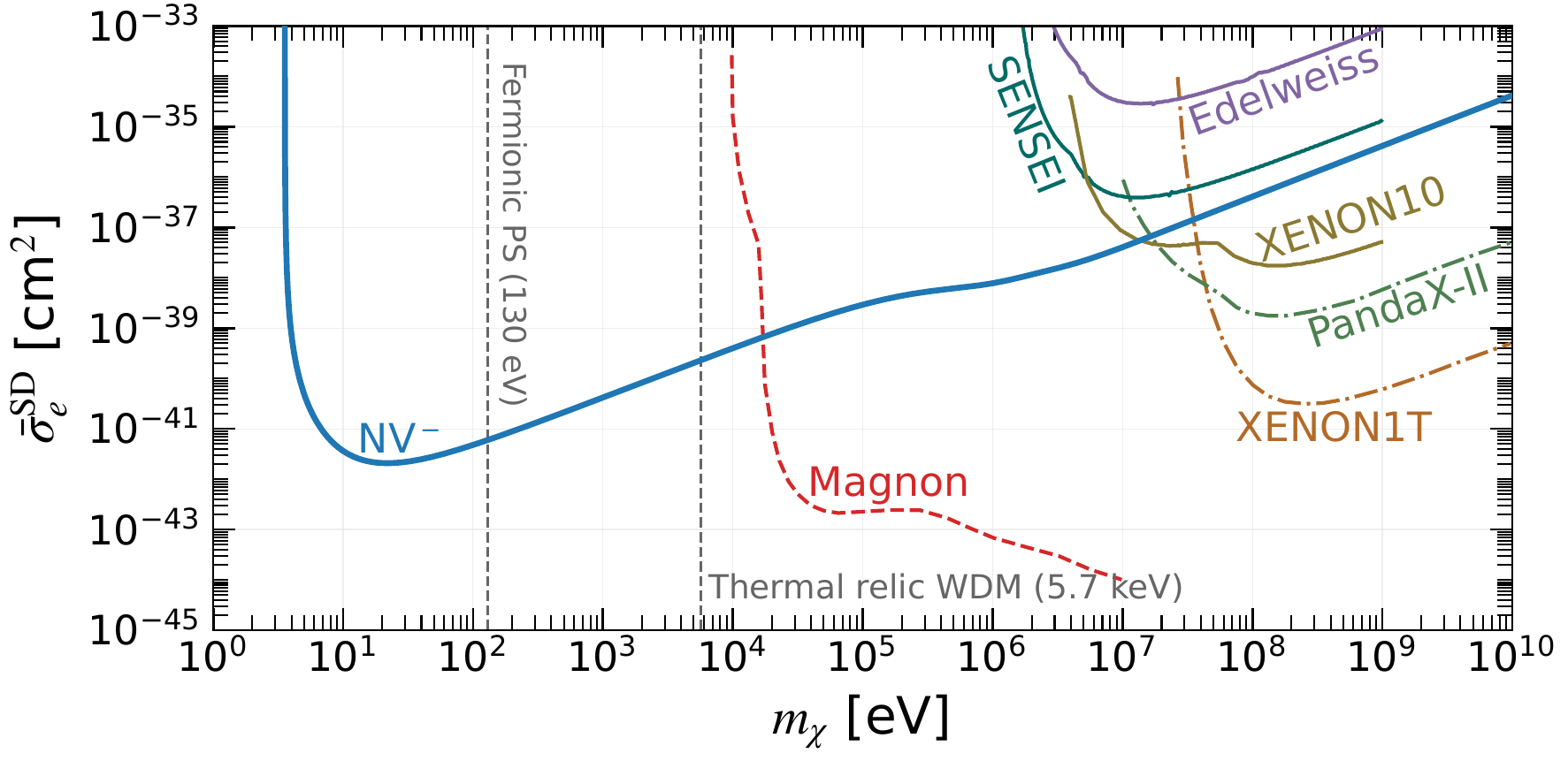}
    \caption{Projected $90\%$ C.L. sensitivity to $\bar{\sigma}_e^{\rm SD}$ for ${\rm NV}^{-}$ centers,
compared with existing limits,  the YIG magnon projection, and astrophysical mass bounds.}
    \label{fig:ElasticReach}
\end{figure}

Figure~\ref{fig:ElasticReach} shows the projected sensitivity (solid blue curve) as a function of $m_\chi$.
The remarkably low spin excitation energy extends the kinematic mass reach well below 
that of conventional electronic excitations and proposed meV-threshold magnon detectors 
\cite{Trickle,Esposito:2022bnu,MaroccoWheater2025}.
The sensitivity decreases rapidly near the kinematic threshold of $m_\chi\simeq3.55\,{\rm eV}$, 
where only the high-speed tail of the DM velocity distribution contributes.
The best sensitivity is reached at $m_\chi\simeq22\,{\rm eV}$,
with $\bar{\sigma}_e^{\rm SD}\simeq2.1\times10^{-42}\,{\rm cm^2}$.
At larger masses, the decreasing DM flux weakens the sensitivity, 
while the finite spatial extent of the electronic spin density 
further suppresses the spin response at large momentum transfers.

For comparison, 
we show the spin-dependent constraints derived from XENON1T \cite{XENON1T2019} 
and PandaX-II \cite{PandaXII2021} data in Ref.~\cite{LiuSD2022},
and those from XENON10, SENSEI, and EDELWEISS for short-range interactions in Ref.~\cite{CatenaMaterials2023}.
While conventional electron-recoil searches provide stringent constraints at higher DM masses, 
the proposed mechanism extends the sensitivity into the largely unexplored sub-MeV mass region.
We also show the projected sensitivity of a YIG magnon detector ($1\,{\rm kg\,yr}$ exposure 
and $1\,{\rm meV}$ threshold) \cite{Trickle}.
The comparison curves are expressed in our cross-section convention and at $90\%$ C.L.
Despite the smaller exposure and much lower density of active spins, 
the ${\rm NV}^{-}$ projection not only extends the mass reach to substantially lower DM masses,
but also achieves stronger sensitivity in the overlapping mass region below approximately $17\,{\rm keV}$.

Furthermore, 
the interpretation of the projected sensitivity at low DM masses 
depends on the astrophysical viability of the assumed DM population.
The vertical dashed lines in Fig.~\ref{fig:ElasticReach} indicate two astrophysical lower mass bounds at $95\%$ C.L.
The fermionic phase-space (FPS) bound of $130\,{\rm eV}$ \cite{Alvey2021} ,
assuming a single fermionic species constituting all DM, 
can be relaxed if light fermions constitute only a fraction of DM, 
if DM comprises many nearly degenerate fermionic species \cite{Davoudiasl2021},
or in the presence of certain dark-sector interactions \cite{Barir2026}.
For a subdominant DM component, however, 
the projected cross-section sensitivity weakens in inverse proportion to its local abundance fraction.
The lower mass bound of $5.7\,{\rm keV}$ for thermal relic warm DM \cite{WDM2024} 
depends on the DM production history and need not apply to nonthermal DM.
For comparison, the lower mass bound inferred from Lyman-$\alpha$ forest observations 
for canonical ultralight axion DM is $2\times10^{-20}\,{\rm eV}$ \cite{RogersPeiris2021}, 
far below the mass range considered here.
Nevertheless, for bosonic DM with sufficiently large phase-space occupation numbers, 
a wave-like description may become more appropriate \cite{Hui2021,CheongRoddWang2025}.

\textit{Inelastic scattering}---
Inelastic DM--electron scattering has been investigated using data from XENON1T 
\cite{XENON1T2019,LiInelasticSD2023} and SENSEI \cite{SENSEIMINOS2020,GuWuZhu2022}, 
with benchmark mass splittings at the eV to keV scales.
Much smaller mass splittings can arise from suppressed DM-number-violating mass terms
(e.g., $10^{-10}$--$10^{-3}\,{\rm eV}$) \cite{Cirelli2012,TulinYuZurek2012},
or hyperfine interactions in atomic DM \cite{Kaplan2010,Cline2012}.

We consider inelastic DM scattering $\chi_2\to\chi_1$
with a mass splitting $\delta=m_{\chi_2}-m_{\chi_1}$.
The kinematic condition for spin excitation is
$m_{\chi_2}(\gamma-1)\geq\Delta E_\pm-\delta$, where $\gamma=(1-v^2)^{-1/2}$.
For $\delta<\Delta E_\pm$, the kinematic mass threshold is
$m_{\chi_2}^{\rm min}\simeq2(\Delta E_\pm-\delta)/v_{\rm max}^2$,
whereas for $\delta\geq\Delta E_\pm$, the incident kinetic-energy threshold vanishes.
As a benchmark, we consider an off-diagonal axial-vector contact interaction 
whose nonrelativistic limit is proportional to
${\boldsymbol S}_\chi\cdot{\boldsymbol S}_e |\chi_1\rangle\langle\chi_2|+\mathrm{h.c.}$.

\begin{figure}[t]
    \centering
    \includegraphics[width=\columnwidth]{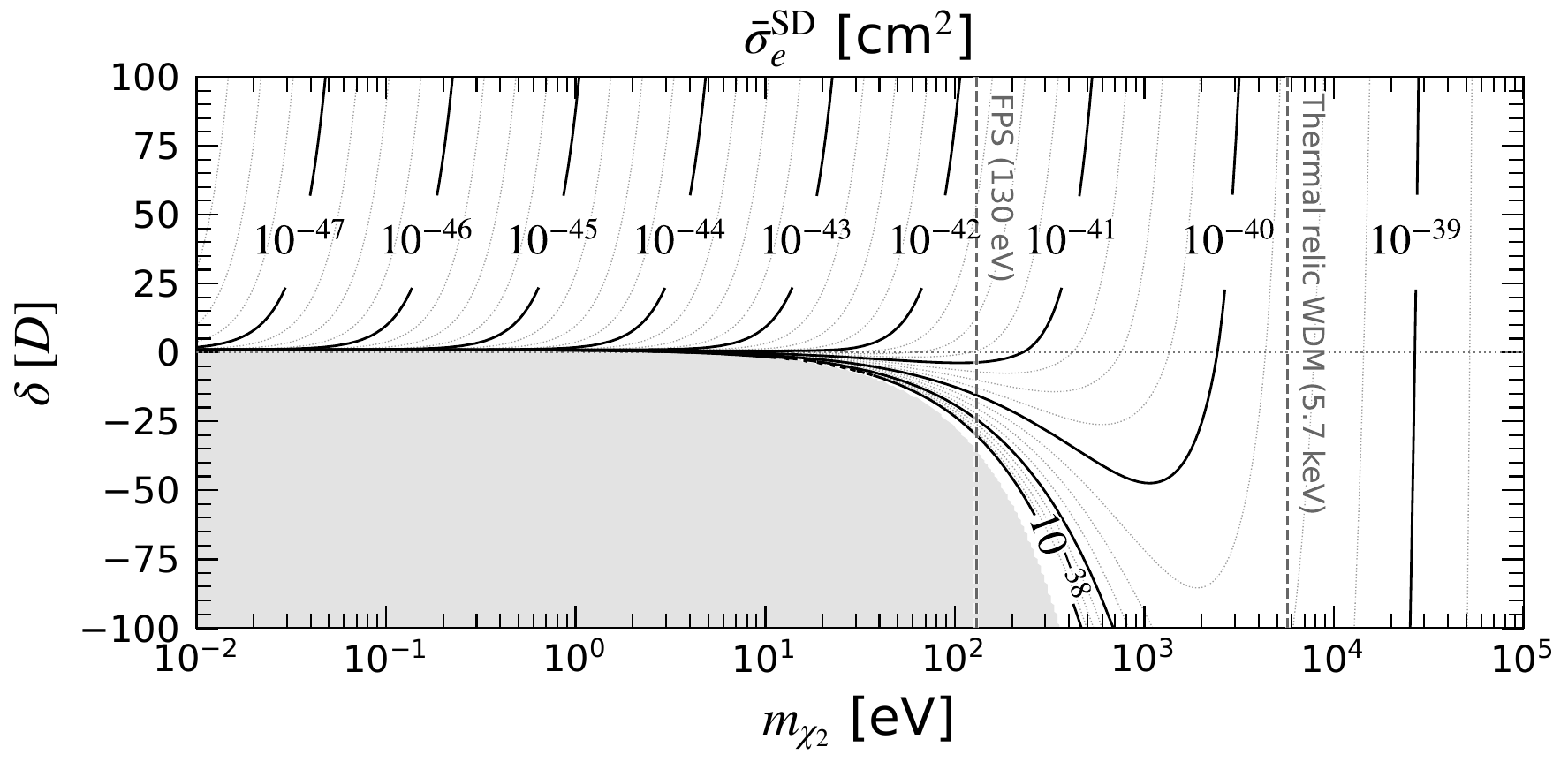}
    \caption{Projected $90\%$ C.L. sensitivity to $\bar{\sigma}_e^{\rm SD}$ 
    in the $(m_{\chi_2},\delta)$ plane. The gray region is kinematically forbidden.}
    \label{fig:InelasticCounters}
\end{figure}
Figure~\ref{fig:InelasticCounters} shows the projected sensitivity in the $(m_{\chi_2},\delta)$ plane,
assuming that all local DM resides in the initial state $\chi_2$.
Exothermic scattering ($\delta>0$) not only extends the kinematic mass reach 
but also substantially enhances the sensitivity at low DM masses.
For $\delta\geq D$, spin excitations become kinematically accessible even for sub-eV DM.
For instance, at $m_{\chi_2}=10^{-2}\,{\rm eV}$ and $\delta=100D$, 
the projected sensitivity reaches $\bar{\sigma}_e^{\rm SD}\simeq10^{-48}\,{\rm cm^2}$.
Exothermic scattering can also yield stronger sensitivity in the mass region accessible to elastic scattering.
At $m_{\chi_2}=130\,{\rm eV}$, corresponding to the FPS bound, 
the projected sensitivity is a factor of $4.5$ stronger for $\delta=100D$ than for elastic scattering.
In contrast, endothermic scattering ($\delta<0$) requires additional kinetic energy 
to compensate for the mass splitting,
thereby increasing the kinematic mass threshold and weakening the sensitivity.
For $\delta=-100D$, the kinematic threshold increases to approximately $360\,{\rm eV}$.
At sufficiently large DM masses, the kinetic energy dominates over the mass splitting, 
and the sensitivity approaches the elastic result.

\textit{Absorptive scattering}---
DM absorption accompanied by the emission of a light particle 
provides an alternative avenue for probing light DM by utilizing its rest-mass energy.
Such processes have been investigated for both fermionic
\cite{DrorAbsorption2020,DrorElectron2021} and bosonic DM \cite{HochbergDarkCompton2022}.
Searches for fermionic DM absorption on electrons using data from PandaX-4T \cite{PandaXAbsorption2022},
XENONnT \cite{XENONnTAbsorption2025}, and CDEX-10 \cite{CDEXAbsorption2026}
have probed DM masses down to $100\,{\rm eV}$. 
Unlike resonant absorption, 
absorptive scattering can induce discrete spin transitions over a continuous range of DM masses, 
since the outgoing particle can carry away the excess energy.

Neglecting the incident DM velocity, the lattice recoil energy, 
and the mass of the outgoing fermion, 
energy conservation gives $q_\pm=m_\chi-\Delta E_\pm$,
where $q_\pm$ is the magnitude of the momentum transfer to the target.
The kinematic mass threshold is therefore
$m_\chi^{\rm min}=\Delta E_\pm$.
As a benchmark, we consider the axial-vector interaction
for fermionic DM absorption studied in
Refs.~\cite{PandaXAbsorption2022,XENONnTAbsorption2025,CDEXAbsorption2026}.
The total absorption rate is given by
\begin{equation}
    R_{\rm abs}=
    4N_{\rm NV}\frac{\rho_\chi}{m_\chi}
    \bar{\sigma}_e^{\rm abs}
    \sum_{\pm}
    \frac{q_\pm^2}{m_\chi^2}
    \mathcal{F}_{\rm NV}(q_\pm)
    \Theta(q_\pm),
    \label{eq:AbsorptionRate}
\end{equation}
where $\bar{\sigma}_e^{\rm abs}$ is the reference absorption cross section 
defined in Refs.~\cite{PandaXAbsorption2022,XENONnTAbsorption2025,CDEXAbsorption2026}.
Unlike elastic and inelastic scattering,
the absorption rate is independent of the DM velocity
distribution at leading order.
For $m_\chi\gg\Delta E_\pm$ and fixed $\bar{\sigma}_e^{\rm abs}$,
the mass dependence of the rate is governed by the DM number density 
and the finite-momentum spin response of the target.

\begin{figure}[t]
    \centering
    \includegraphics[width=\columnwidth]{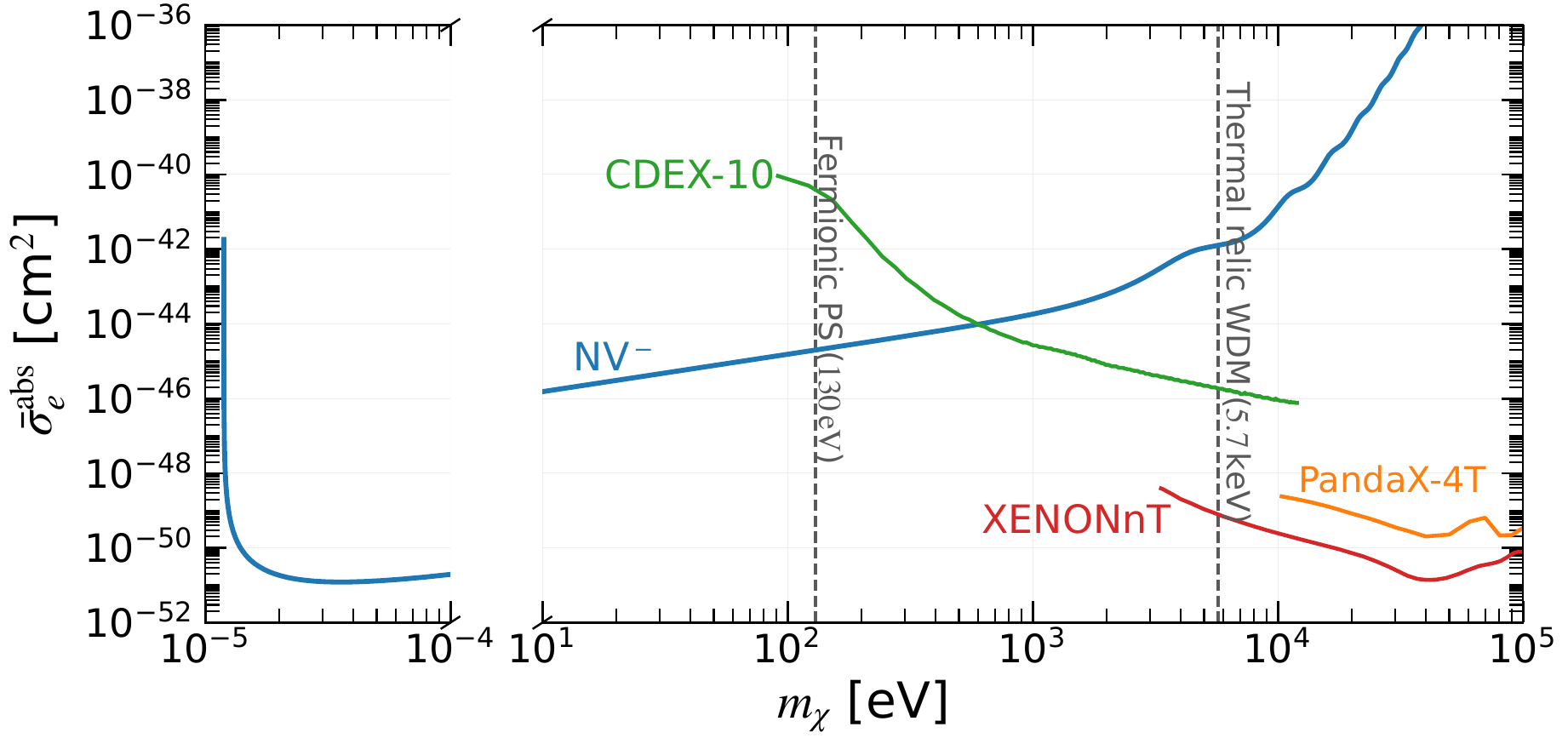}
    \caption{Projected $90\%$ C.L. sensitivity to $\bar{\sigma}_e^{\rm abs}$,
    compared with existing limits and astrophysical mass bounds.}
    \label{fig:AbsorptionReach}
\end{figure}
Figure~\ref{fig:AbsorptionReach} shows the projected sensitivity.
For $D\ll m_\chi$ and $\mathcal F_{\rm NV}(q)\simeq1$,
the projected limit decreases linearly with decreasing DM mass 
owing to the increasing DM number density.
The sensitivity weakens near the kinematic threshold
due to the vanishing final-state phase space, 
and at large masses due to the decreasing DM number density
and the finite-momentum suppression of the spin response.
The best formal sensitivity is reached at $m_\chi\simeq3D\simeq35.7\,\mu{\rm eV}$.

For comparison, we show the existing constraints on
the axial-vector interaction derived from CDEX-10, PandaX-4T, and XENONnT data
\cite{CDEXAbsorption2026,PandaXAbsorption2025,XENONnT2022,XENONnTAbsorption2025}.
Remarkably, even above the FPS bound, 
the projected sensitivity surpasses the CDEX-10 constraint in the mass range
$130\,{\rm eV}\lesssim m_\chi\lesssim600\,{\rm eV}$,
by up to approximately four orders of magnitude.

\textit{Conclusion}---
The $\mu{\rm eV}$-scale spin excitation energy of ${\rm NV}^{-}$ centers 
enables access to light DM masses and small dark-sector mass splittings 
motivated by theoretical models but largely unexplored by existing direct-detection experiments.
Beyond extending the kinematic reach, 
this approach offers complementary sensitivity to DM interactions with electron spins.
Notably, for absorptive scattering, 
the projected sensitivity surpasses the existing CDEX-10 constraint
by up to four orders of magnitude above the FPS bound.

Realizing these sensitivities requires addressing the experimental challenges outlined above, 
while their interpretation at low DM masses is subject to astrophysical considerations.
Higher-order spin operators and spin--lattice couplings may provide additional detection channels, 
further expanding the potential of localized spin systems for probing DM interactions.

\section*{Acknowledgements}
K. M. is supported by the Shaanxi Fundamental
Science Research Project for Mathematics and Physics (Grant No. 25JSY031)

\bibliography{noteNitrovac}

\end{document}